\documentclass[%
reprint,
superscriptaddress,
 amsmath,amssymb,
 aps,
prx,
]{revtex4-2}

\usepackage{graphicx}
\usepackage{dcolumn}
\usepackage{bm}
\usepackage{siunitx}
\usepackage{braket}
\usepackage{multirow}
\usepackage{csquotes}
\usepackage{soul}
\usepackage{color}

\begin{document}

\preprint{APS/123-QED}

\title{Modeling Magnetic Excitations in a Non-Kramers Rare-Earth System with Competing Interactions}

\author{Maximilian Spitaler}
\affiliation{PSI Center for Neutron and Muon Sciences, 5232 Villigen PSI, Switzerland}

\author{Daniel G. Mazzone}
\affiliation{PSI Center for Neutron and Muon Sciences, 5232 Villigen PSI, Switzerland}

\author{Jakob Lass}
\affiliation{PSI Center for Neutron and Muon Sciences, 5232 Villigen PSI, Switzerland}

\author{Abhijit Bhat Kademane}
\affiliation{University of Stavanger, 4036 Stavanger, Norway}%

\author{Vladimir Pomjakushin}
\affiliation{PSI Center for Neutron and Muon Sciences, 5232 Villigen PSI, Switzerland}%

\author{Hai-Feng Li}
\affiliation{Institute of Applied Physics and Materials Engineering, University of Macau, Avenida da Universidade, Taipa, Macao SAR 999078, China}

\author{Diana L. Quintero Castro}
\email{diana.quintero-castro@psi.ch}
\affiliation{PSI Center for Neutron and Muon Sciences, 5232 Villigen PSI, Switzerland}%
\affiliation{University of Stavanger, 4036 Stavanger, Norway}

\date{\today}

\begin{abstract}
We present a comprehensive single-crystal study on the non-Kramers zigzag ladder compound SrTm\textsubscript{2}O\textsubscript{4} using neutron scattering. We derive the microscopic exchange interaction through a model of the low-energy dispersing crystal-field excitations using spin-wave theory accounting for the full $J=6$ manifold and in terms of an effective low-energy pseudospin-$1/2$ model, which takes the form of a transverse-field Ising model. The intrinsic transverse field is determined by the crystal-field gap and is found to be the dominant energy scale, pushing the system towards a disordered phase with enhanced quantum fluctuations. 
The combination of competing interactions within triangular zigzag chains and frustrated interchain interactions with the non-Kramers pseudodoublet ground state with strong Ising-type single-ion anisotropy makes SrTm\textsubscript{2}O\textsubscript{4} an interesting member of the SrRE\textsubscript{2}O\textsubscript{4} family.

\end{abstract}

\maketitle


\section{Introduction}

The excitation spectrum of complex magnetic quantum materials encodes a wealth of information about their fundamental properties, which can be accessed by inelastic neutron scattering. However, extraction of the underlying physics requires theoretical model Hamiltonians, whose simulated excitation spectra can be refined against experimental measurements. One particularly interesting and increasingly prominent class of systems are non-Kramers rare-earth magnets, which realize a diverse range of exotic physics, including quantum spin ice  \cite{Savary2017, Sibille2017, Sibille2018, Rau2019}, nematic quantum phase transitions \cite{Maharaj2017, Massat2022}, and unconventional quantum phases in triangular lattice materials \cite{Shen2019, Li2020a, Hu2020} and Shastry-Sutherland lattice magnets \cite{Duan2024}.

The strong spin-orbit coupling (SOC) in rare-earth elements intertwines the spin and orbital degrees of freedom in $f$-electron systems, necessitating a description in terms of their total angular momentum $J$. The crystal-electric field (CEF) further splits this $J$-manifold into CEF states, governed by the local lattice environment and Kramers' theorem. Given an odd number of electrons per site and a half-integer spin, time-reversal symmetry requires that the CEF states are at least twofold degenerate. In the opposite case of non-Kramers ions with an even number of electrons embedded in a sufficiently low-symmetry crystal environment, the CEF states consist of singlets without symmetry protected degeneracies. If the two lowest-energy CEF states are sufficiently close in energy but isolated from higher excited states, they form a pseudodoublet that can be mapped onto a transverse-field Ising model (TFIM) with pseudospin $1/2$ and an intrinsic transverse field determined by the CEF gap \cite{Wang1968, Chen2019}.

\begin{figure}[b]
    \centering
    \includegraphics[width=\linewidth]{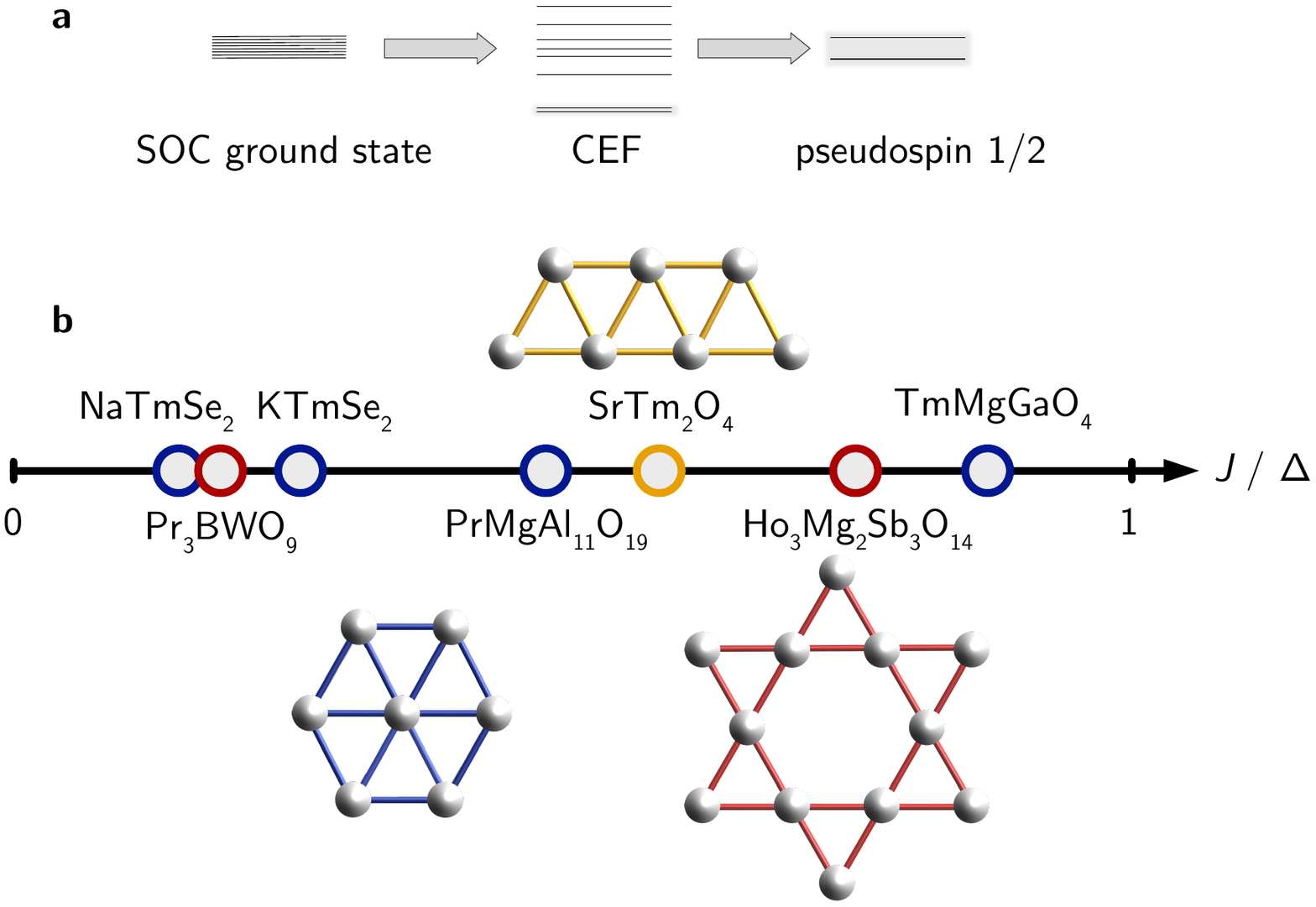}
    \caption{The pseudospin-$1/2$ description with an intrinsic transverse field given by the CEF gap $\Delta$ originates from the SOC ground state multiplet if the local lattice and time-reversal symmetry do not protect degeneracies (a). The combination with sufficiently strong interactions with respect to the CEF gap (b) can lead to unconventional magnetic states driven by magnetic frustration and quantum fluctuations ($J/\Delta$ values taken from references in the text).}
    \label{fig:intro_fig}
\end{figure}

Despite being a canonical example of quantum magnetism, experimental realizations of the TFIM are scarce. In the case of Kramers ions such as Co\textsuperscript{2+}, the transverse field can be introduced by applying an external magnetic field orthogonal to the Ising spin direction \cite{Coldea2010, Faure2018}.  However, in recent years, examples of the intrinsic TFIM describing non-Kramers ions on frustrated lattices have gained increasing attention as a way to study the combined effect of magnetic frustration and quantum fluctuations. Prominent examples can be found in the triangular lattice materials TmMgGaO\textsubscript{4} \cite{Shen2019, Li2020,Li2020a, Hu2020, Dun2021a}, KTmSe\textsubscript{2} \cite{Zheng2023}, NaTmSe\textsubscript{2} \cite{Zhang2025} and PrMgAl\textsubscript{11}O\textsubscript{19} \cite{Ma2024, Kumar2025, devi2026revisitinglowtemperaturestatenonkramers}, tripod kagome Ho\textsubscript{3}Mg\textsubscript{2}Sb\textsubscript{3}O\textsubscript{14} \cite{Dun2017, Dun2020} and breathing kagome system Pr\textsubscript{3}BWO\textsubscript{9} \cite{Nagl2024}. 
Sufficiently strong magnetic interactions compared to single-ion CEF energies ($J/\Delta$ in Fig. \ref{fig:intro_fig}) push the system towards long-range order, whereas competing interactions can stabilize unconventional magnetic states.

\begin{figure}[t]
\includegraphics[width=\linewidth]{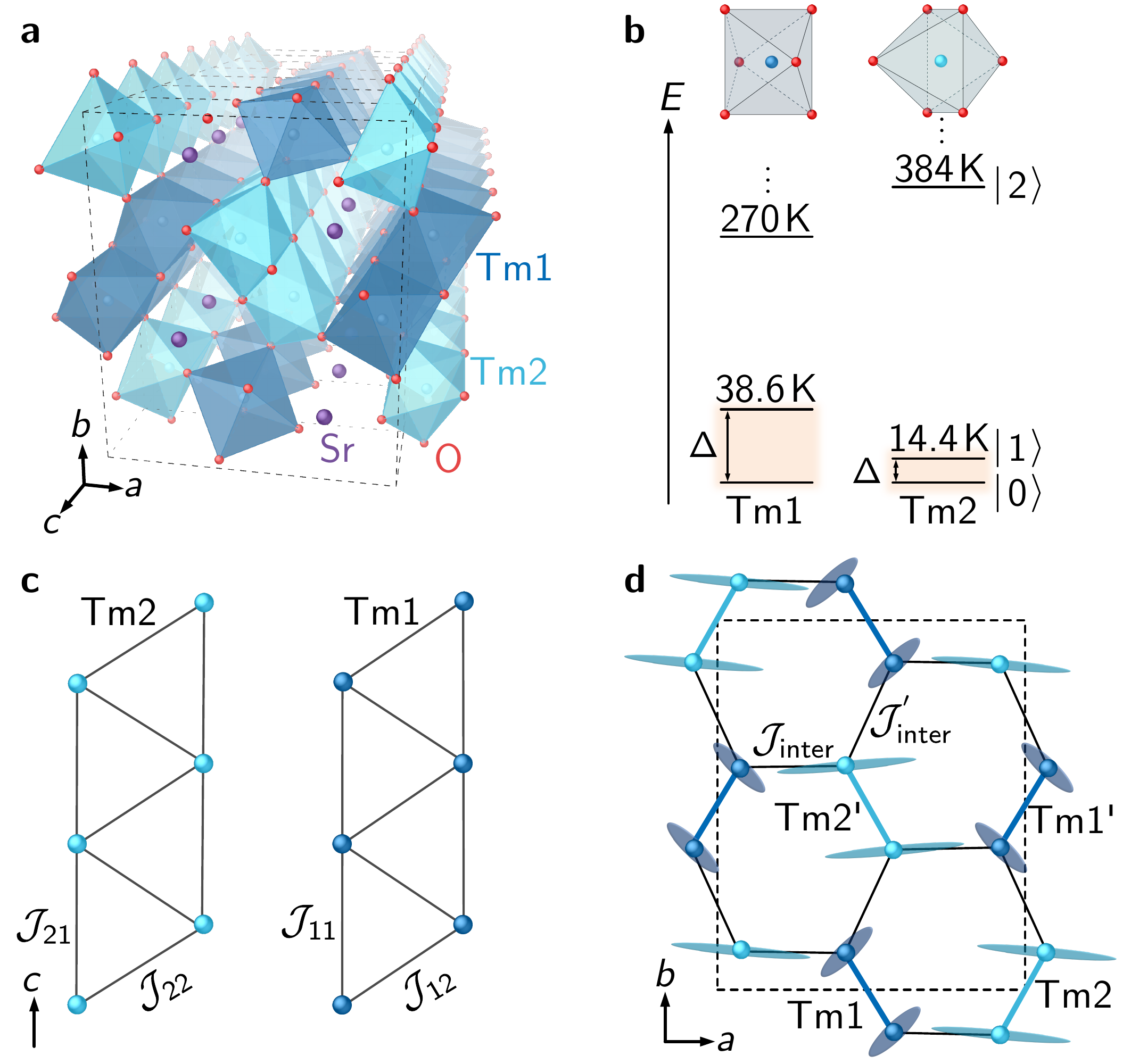}
\caption{Orthorhombic crystal structure (a) of SrTm\textsubscript{2}O\textsubscript{4} showing the Tm atoms (Tm1 dark and Tm2 light blue). They are arranged in triangular zigzag ladders running along the $c$-axis, and in distorted hexagons within the $ab$-plane. The local CEF oxygen environments (local point group $C_s$) are indicated, possessing a mirror plane perpendicular to the $c$-axis as their only symmetry element. The CEF level scheme (b) shows the low-lying two-singlet system separated by the gap $\Delta_i$ ($i \in \lbrace \mathrm{Tm1}, \mathrm{Tm2} \rbrace$) marked in orange color, which is well isolated from the higher excited CEF states. The intrachain and interchain interactions are labeled $\mathcal{J}_{ij}$ and are highlighted in figure (c) together with ellipses corresponding to the in-plane anisotropy of the effective $g$-tensor. \label{fig:overview}}
\end{figure}

As indicated in Fig. \ref{fig:intro_fig}, the triangular zigzag ladder compound SrTm\textsubscript{2}O\textsubscript{4} takes a central position in this series of frustrated non-Kramers systems. With twelve $4f$-electrons, Tm\textsuperscript{3+} is a non-Kramers ion with integer spin and total angular momentum $J=6$ ($L=5$, $S=1$). The family of rare-earth magnets SrRE\textsubscript{2}O\textsubscript{4} (RE\textsuperscript{3+} rare-earth ion) reveals substantial geometric frustration \cite{Karunadasa2005} and a rich spectrum of low-temperature magnetism \cite{Petrenko2014}. However, SrTm\textsubscript{2}O\textsubscript{4} does not show signs of magnetic order down to $T=\SI{65}{\milli\K}$ \cite{Li2015}. The crystal structure (space group \emph{Pnam}) is shown in Fig. \ref{fig:overview}. The two crystallographically inequivalent rare-earth sites form a distorted honeycomb lattice in the $ab$-plane, and parallel triangular zigzag ladders along the $c$-direction with nearest- and next-nearest-neighbor Tm-Tm bonds as the legs and rungs of the zigzag ladders. The local CEF oxygen environments (distorted octahedra in Fig. \ref{fig:overview}) possess a mirror plane perpendicular to the $c$-axis as their only symmetry element. The local point group $C_s$ does not protect any degeneracies of the CEF levels.

A common characteristic of the SrRE\textsubscript{2}O\textsubscript{4} series (RE: Nd \cite{Qureshi2021}, Gd \cite{Young2014, Qureshi2022}, Tb \cite{Orlandi2025}, Dy \cite{Fennell2014, Petrenko2017, Gauthier2017}, Ho \cite{Young2013}, Er \cite{Petrenko2008, Hayes2011}, Tm \cite{Li2015, BhatKademane2022, Castro2025}, Yb \cite{QuinteroCastro2012}) is that both sites exhibit strong magnetic single-ion anisotropies, which -- together with competing interactions -- give rise to complex magnetic ground states featuring strongly suppressed ordering temperatures, reduced ordered moments, noncollinear magnetic structures, the coexistence of short-range correlations and long-range order, and complex phase diagrams under magnetic field. Magnetic properties most similar to SrTm\textsubscript{2}O\textsubscript{4} are observed in the non-Kramers compound SrTb\textsubscript{2}O\textsubscript{4} \cite{Orlandi2025}. Despite strongly dispersing crystal-field excitations signifying substantial interactions, the CEF gap separating the two low-lying singlets is too large to allow for long-range magnetic order. At the same time, magnetic Bragg peaks at integer positions emerge under a magnetic field.

In this paper, we report the experimental investigation and subsequent modeling of the low-energy excitation spectrum of the non-Kramers system SrTm\textsubscript{2}O\textsubscript{4}.   Field-dependent inelastic neutron scattering and neutron powder diffraction experiments have been performed on a high-quality single crystal \cite{Li2015} and powders to elucidate its intricate magnetic properties and derive an effective spin Hamiltonian.

\begin{figure}[t]
\includegraphics[width=\linewidth]{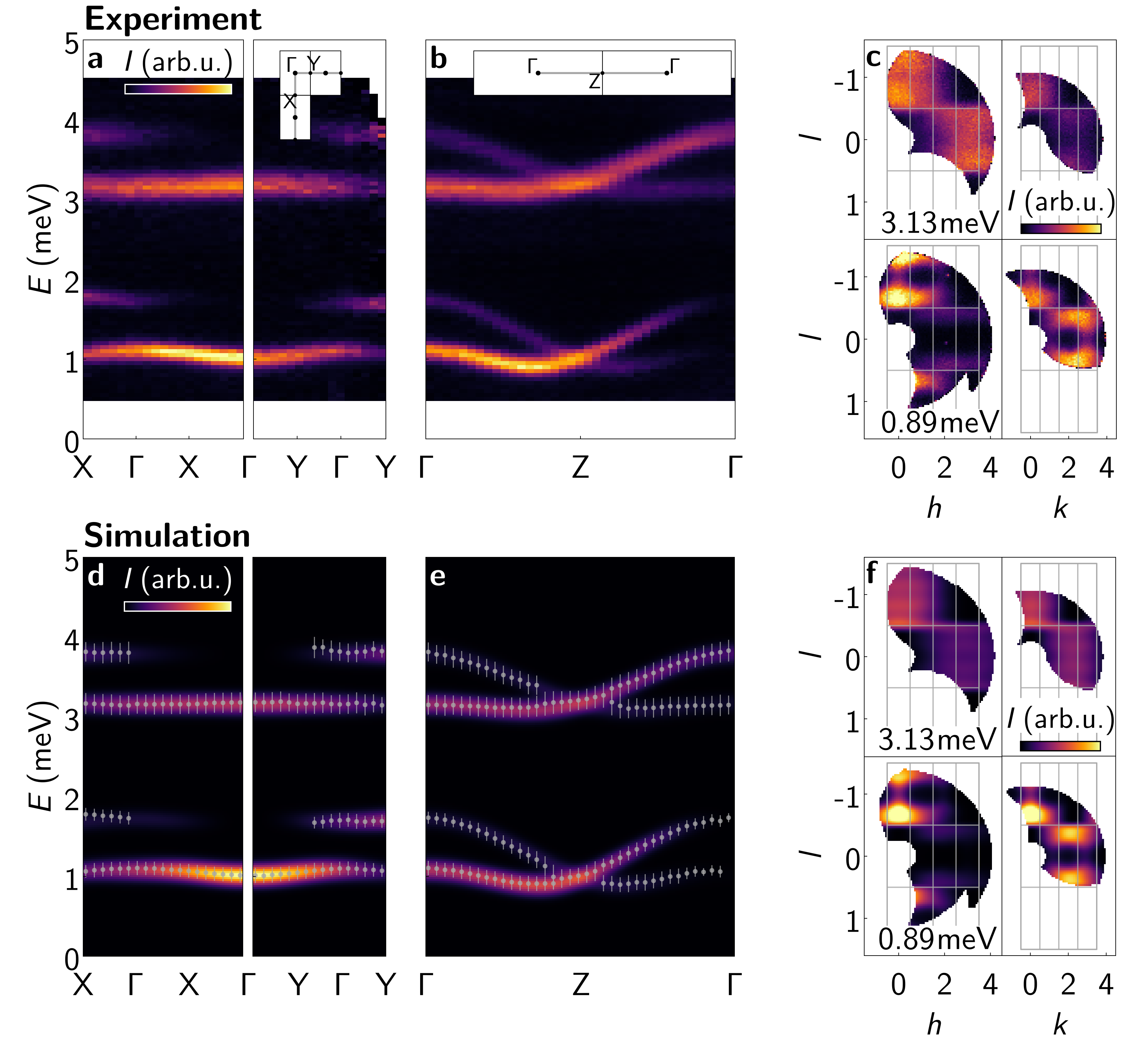}
\caption{\label{fig:dispersion_directions}In-plane and out-of-plane dispersion of the lowest CEF excitation for Tm1 and Tm2. Measurements (a-c) were acquired at CAMEA at $T = \SI{1.6}{\K}$ (compare Ref. \cite{Castro2025}). Simulations (d-f) were performed using generalized spin-wave theory with a Gaussian broadening (FWHM of \SI{0.2}{\milli\eV}) and the interaction values in Table \ref{tab:interactions}. Fitted peak positions (points) and FWHM (bars) are plotted on top of the simulation. The strongest dispersion occurs along $[0\; 0\; L]$ (b, e) with minima at incommensurate momentum positions close to $L\approx \pm 1/3$. Constant energy maps at the band minima (c, f) confirm the good agreement between simulation and experiment.}
\end{figure}

\begin{figure}[t]
\includegraphics[width=\linewidth]{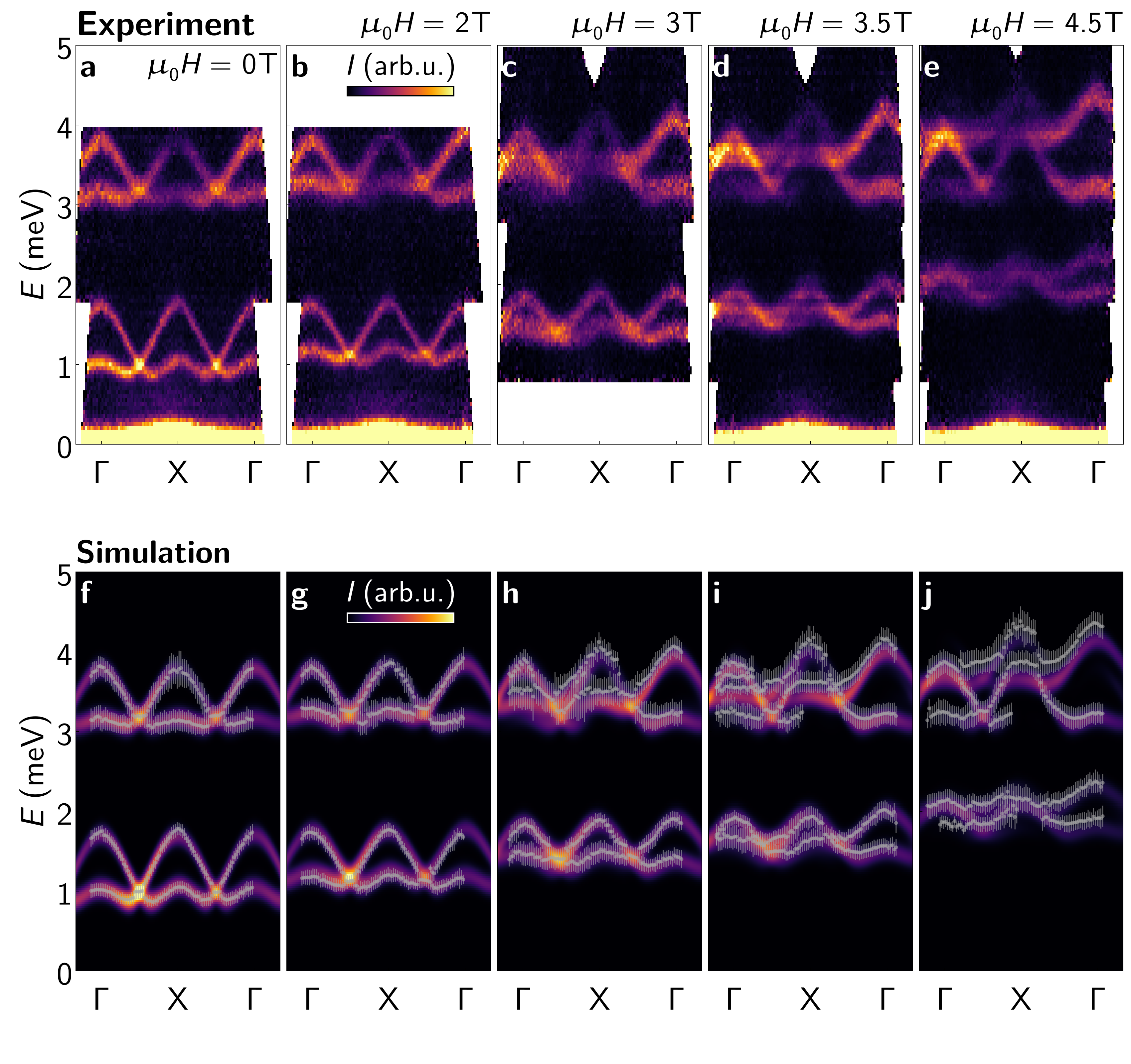}
\caption{\label{fig:dispersion_field} Field-dependent dispersing CEF excitations along $\Gamma-X-\Gamma$ (see FIG. \ref{fig:dispersion_temp}a) for a magnetic field $\mu_0 \bm{H} \parallel [-0.78 \; 0.47 \; 0.40] \; \si{\AA^{-1}}$. The measurements (a-e) have been performed at $T = \SI{0.1}{\K}$ (\SI{0}{\T} and \SI{2}{\T}) and $T = \SI{1.8}{\K}$ (\SI{3}{\T}, \SI{3.5}{\T} and \SI{4.5}{\T}). Simulations (f-j) were performed using generalized spin-wave theory with a Gaussian broadening (FWHM of \SI{0.2}{\milli\eV}) and the interaction values in Table \ref{tab:interactions}. Fitted peak positions (points) and FWHM (bars) are plotted on top of the simulation.}
\end{figure}

\section{Results}
\subsection{Single-Ion Hamiltonian}
The CEF scheme of SrTm\textsubscript{2}O\textsubscript{4} exhibits a singlet ground state and low-lying first excited singlet state isolated from higher excited states for both crystallographic Tm sites (Fig. \ref{fig:overview} and Refs. \cite{BhatKademane2022, Castro2025}).

Building on the analysis of the single-ion CEF Hamiltonian in Ref. \cite{BhatKademane2022}, field-dependent INS measurements were used to obtain a clearer picture of the CEF states. Application of an external magnetic field along the low-symmetry direction $\mu_0\bm{H} \parallel [-0.78 \; 0.47 \; 0.40]\;\si{\AA^{-1}}$ induces a splitting of the low-energy CEF excitations, providing evidence for a rotation of the in-plane easy magnetization axis direction for both crystallographic Tm sites. The two Tm sites can be separated into different magnetic sites (Tm1' and Tm1, Tm2' and Tm2), which are related by a mirror plane perpendicular to the $b$-axis. The local easy magnetization axes enclose an angle of $\pm$ \SI{44}{\degree} (Tm1/Tm1') and $\pm$ \SI{5}{\degree} (Tm2/Tm2') with respect to the crystallographic $a$-axis. The $c$-axis is the hard magnetization axis, which is in agreement with macroscopic magnetization results \cite{BhatKademane2022}. The spatial anisotropy of the magnetic response is indicated in Fig. \ref{fig:overview}d with ellipses representing the relative size of the in-plane effective $g$-tensor. It illustrates that the Ising-like magnetic anisotropy is more pronounced for Tm2/Tm2' than for Tm1/Tm1'. In the following, the $z$-axis will denote the local easy magnetization axis direction individually defined for each Tm site. In this coordinate system, the singlet ground and first excited state $\ket{0}$ and $\ket{1}$ can be approximately written down as
\begin{align*}
\ket{0} = c^{(0)}_{m_J = -6} \ket{m_J = -6} + c^{(0)}_{m_J = +6} \ket{m_J = +6} + \ldots \\
\ket{1} = c^{(1)}_{m_J = -6} \ket{m_J = -6} - c^{(1)}_{m_J = +6} \ket{m_J = +6} + \ldots
\end{align*}
with $\lvert c^{(0)}_{m_J = -6}\rvert^2 + \lvert c^{(0)}_{m_J = +6}\rvert^2 \approx 0.85$ and $\lvert c^{(1)}_{m_J = -6}\rvert^2 + \lvert c^{(1)}_{m_J = +6}\rvert^2 \approx 0.88$ for Tm2.

\subsection{Microscopic Modeling}

The microscopic interactions were determined by refining the dispersion of the low-energy CEF excitations below \SI{5}{\milli\eV} using generalized spin-wave theory implemented in the Julia software package SU(N)NY \cite{Dahlbom2025, sunny}.

Based on the single-ion Hamiltonian, the low-energy dispersion shown in Fig. \ref{fig:dispersion_directions} arises from Tm2 (CEF gap $\Delta_{\mathrm{Tm}2}$) and the higher-energy one from Tm1 (CEF gap $\Delta_{\mathrm{Tm}1}$) \cite{kademane2022}. They reveal a weak dispersion in the plane (Fig. \ref{fig:dispersion_directions}a,d) and a steeper dispersion along the zigzag ladder direction $[0 \; 0 \; L]$ from $\Gamma-Z$ (Fig. \ref{fig:dispersion_directions}b,e). The bandwidth of \SI{0.9}{\milli\eV} is comparable to the lowest CEF gap and both bands show minima along $[0 \; 0 \; L]$ close to $L\approx \pm 1/3$, which are more pronounced for the lower band (see also Fig. \ref{fig:dispersion_directions}c, f).

The minimal set of intersite interactions $\mathcal{J}_{ij}$ we considered is indicated in Fig. \ref{fig:overview}c. The dispersion along $[0\;0\;L]$ is predominantly determined by the rung and leg interactions $\mathcal{J}_{\mathrm{rung}}$ and $\mathcal{J}_{\mathrm{leg}}$, while the interchain interactions $\mathcal{J}_{\mathrm{inter}}$ and $\mathcal{J}_{\mathrm{inter}}'$ connecting Tm1 and Tm2 zigzag ladders are responsible for the in-plane dispersion. $\mathcal{J}_{\mathrm{inter}}$ and $\mathcal{J}_{\mathrm{inter}}'$ also induce a band splitting along $[0 \; 0 \; L]$ if they are stronger than the intrachain interactions. 

We employed a fitting procedure based on generalized spin-wave theory. These calculations use the full $J=6$ Hamiltonian 
\[
\hat{\mathcal{H}} = \frac{1}{2}\sum_{i,j} \mathcal{J}_{ij} \hat{\bm{J}}_i \cdot \hat{\bm{J}}_j + \sum_i \hat{\mathcal{H}}^{\mathrm{local}}_i
\]
and CEF parameters to fit the dispersion of the low-energy excitations. Each fitted experimental Gaussian peak is assigned to a calculated band $E_\lambda (\boldsymbol{q})$ based on the closest match in energy and intensity difference. Focusing on the low-energy excitations below \SI{5}{\milli\eV}, there are four possible bands for Tm1 and Tm2, respectively. The quadratic energy difference between the experimentally observed peak and assigned band is minimized. Since the CEF levels are renormalized by the exchange interactions, the CEF gaps $\Delta_{\mathrm{Tm1}}$ and $\Delta_{\mathrm{Tm2}}$ were included as free parameters in the fit while keeping the CEF states unchanged. We note that the large parameter space spanned by 30 symmetry-allowed CEF parameters did not allow for a simultaneous refinement of the CEF parameters and exchange interactions.

\begin{figure}[t]
\includegraphics[width=\linewidth]{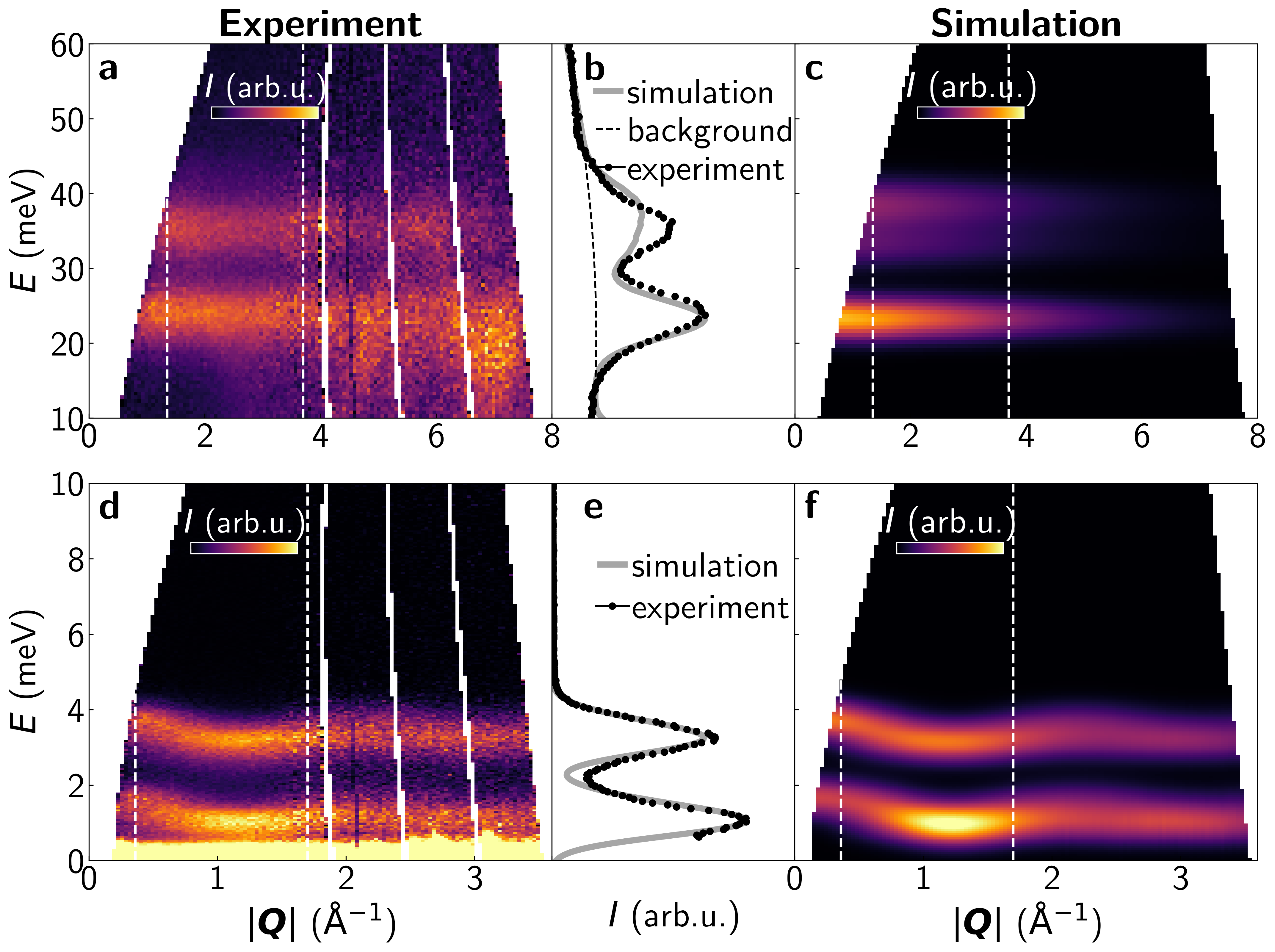}
\caption{Comparison between the experimental and simulated powder inelastic neutron scattering spectrum and derived CEF levels. The measurements at $T = \SI{5}{\K}$ at the time-of-flight spectrometer MAPS with incident energies $E_i$ of \SI{130}{\milli\eV} (a) and \SI{26}{\milli\eV} (d) have been reported in Ref. \cite{BhatKademane2022}. The simulation (c, f) is based on the full $\mathrm{SU}(N)$ model in SU(N)NY with interaction values from Table \ref{tab:interactions}. The intensity maps are obtained by averaging over randomized momentum transfer directions with fixed radius $\lvert \bm{Q} \rvert$.  The measured and simulated intensities integrated between \SI{0.36}{\AA^{-1}} and \SI{1.7}{\AA^{-1}} (white dashed lines) for $E_i$ of \SI{130}{\milli\eV} and between \SI{1.35}{\AA^{-1}} and \SI{3.7}{\AA^{-1}} for $E_i$ of \SI{26}{\milli\eV} are depicted in the central panels (b) and (e).
\label{fig:CEF_powder}}
\end{figure}

The obtained fit parameters are summarized in Table \ref{tab:interactions} and the resulting simulated excitation spectra are illustrated in Fig. \ref{fig:CEF_powder} for a powder average and in Fig. \ref{fig:dispersion_directions} for in-plane wavevector directions (d) and along the zigzag ladder direction (e).  The calculated intensities include a Gaussian broadening with full-width at half-maximum (FWHM) of \SI{0.2}{\milli\eV} corresponding to the instrumental resolution. The fitted peaks (points) and FWHMs (bars) are overplotted for comparison.

\begin{figure}[t]
\includegraphics[width=\linewidth]{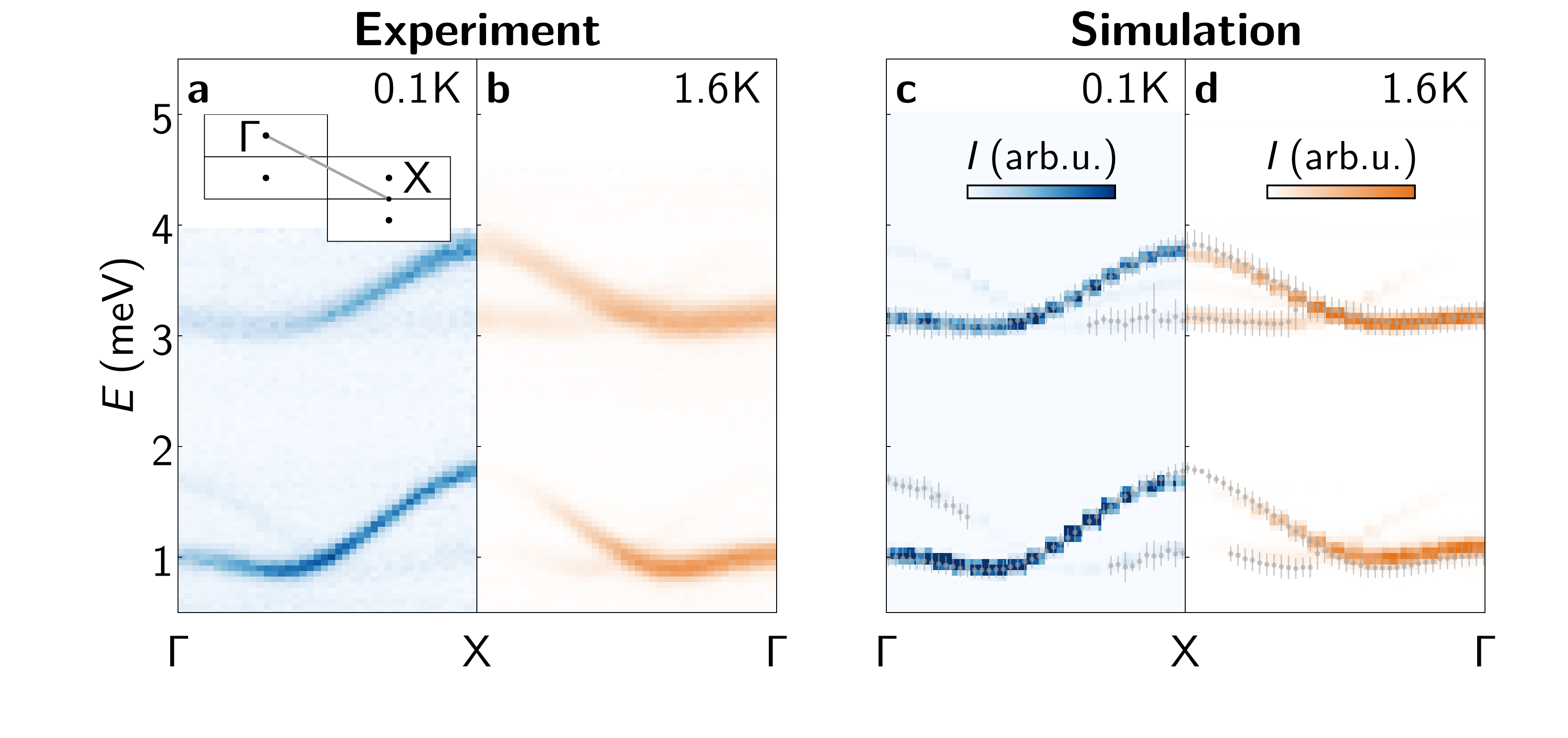}
\caption{\label{fig:dispersion_temp} Temperature-dependent dispersing CEF excitations along a diagonal path connecting $\Gamma-X$ (a) for $T = \SI{0.1}{\K}$ and \SI{1.6}{\K}. The measurements (b, c) and simulations (d, e) do not show any observable temperature dependence.  Simulations were performed using Langevin spin dynamics at finite temperature and the interaction values in Table \ref{tab:interactions}. Fitted peak positions (points) and FWHM (bars) are plotted on top of the simulation.}
\end{figure}

In agreement with simulations using Langevin dynamics to include thermal fluctuations at finite temperature, the dispersing low-energy CEF excitations exhibit no measurable temperature dependence between $T = \SI{2}{\K}$ and \SI{0.1}{\K} (Fig. \ref{fig:dispersion_temp}). In particular, there is no detectable softening of the modes at the band minima, despite the presence of a broad peak in the specific heat around \SI{0.19}{\K} \cite{Castro2025}. 

Under a magnetic field $\mu_0 \bm{H} \parallel [-0.78 \; 0.47 \; 0.40]\;\si{\AA^{-1}}$, chosen such that it has transverse and longitudinal field components for all Tm sites, the bands split and shift to higher energies (Fig. \ref{fig:dispersion_field}). The magnetic field is oriented at \SI{31}{\degree} from the $a$-axis and \SI{24}{\degree} from the 
$ab$-plane. Therefore, the projection onto the local easy magnetization axis differs strongly between Tm1 and Tm1' and this disparity yields a large splitting of the upper Tm1 band. At the same time, the difference between Tm2/Tm2' is less significant. However, the overall energy shift is larger due to the stronger Ising anisotropy. 

\subsection{Pseudospin-1/2 Transverse-Field Ising Model}

Because the energy separation between the higher excited states and the two low-lying singlets is large compared to the energy scale of interactions, the temperature and the magnetic field, we can formulate an equivalent effective low-energy model in terms of the transverse-field Ising model. The dominant component of the off-diagonal matrix element $\bra{0} \hat{\bm{J}} \ket{1}$ is along the local Ising axis $z$ and $\bra{0}\hat{\bm{J}}\ket{0} = \bra{1}\hat{\bm{J}} \ket{1} = 0$ for the singlet CEF states, such that a projection of the full Hamiltonian onto the lowest pair of non-Kramers singlets yields the TFIM
\[
\hat{\mathcal{H}} = \frac{1}{2}\sum_{ i, j} \Tilde{\mathcal{J}}_{ij} \hat{S}^z_i \hat{S}^z_j - \sum_i \Delta_i \hat{S}^x_i - \sum_i \mu_{\mathrm{B}} g^{zz}_i  \hat{S}^z_i (\bm{e}_i^z \cdot \bm{B})
\]
with a pseudospin-$1/2$ degree of freedom. Here, the pseudospin operators $\hat{S}^\alpha_i$ can be expressed using the states $\ket{\pm} \simeq \ket{m_J = \pm6}$ via $\hat{S}^z_i = \dfrac{1}{2} \left(\ket{+}\bra{+} -  \ket{-}\bra{-} \right)$ and $\hat{S}^\pm _i = \ket{\pm}\bra{\mp}$ (see Appendix \ref{sec:appendix:tfim}).

Only one component of the pseudospin operator, $\hat{S}^z_i$, is odd under time-reversal symmetry and carries a magnetic dipole moment, the others are higher-order multipoles and therefore do not couple to the external magnetic field. The longitudinal field direction $\boldsymbol{e}_i^z$ points along the local easy magnetization axis $z$ and differs between Tm sites. The transverse field is intrinsically determined by the CEF splitting $\Delta_i$.

\begin{figure}[t]
\includegraphics[width=\linewidth]{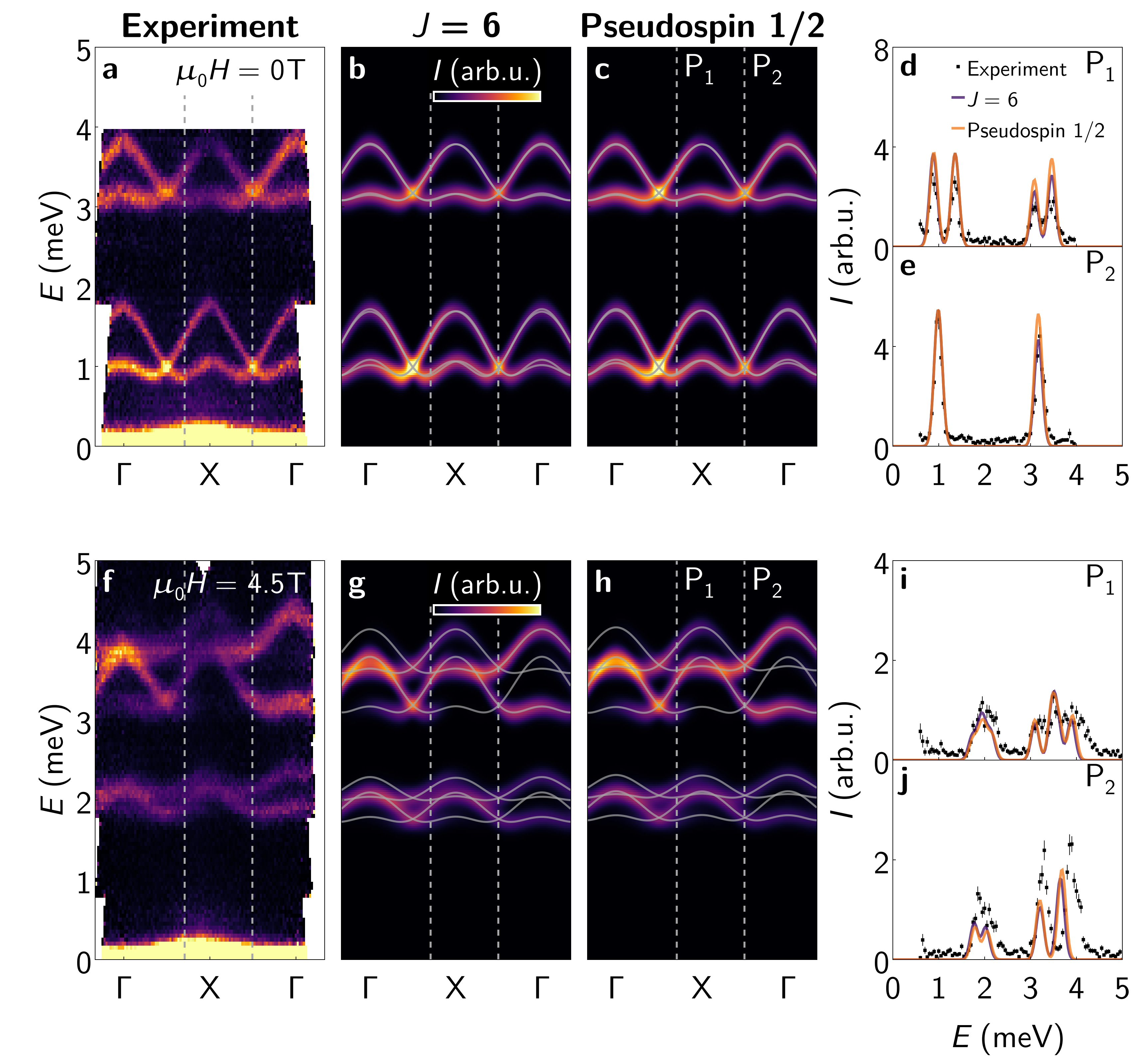}
\caption{\label{fig:pseudospin_comparison}Comparison between the experimental data (a, f), the full $J=6$ model (b, g) (showing only the low-energy excitations) and the equivalent effective pseudospin-$1/2$ model (c, h) along the diagonal path $\Gamma-X$ at a magnetic field of $\mu_0 H = \SI{0}{\T}$ and \SI{4.5}{\T}. Individual one-dimensional linecuts at $\boldsymbol{q}$-points P\textsubscript{1} and P\textsubscript{2} comparing experiment and both models show a good agreement. Due to the different spin values, an analytic rescaling factor $J(J+1) / S(S+1)$ is applied. The calculated peaks have a fixed Gaussian broadening of \SI{0.2}{\milli\eV}. }
\end{figure}

Owing to the different spin value, the interactions and the effective $g$-factor need to be rescaled in the pseudospin-$1/2$ model with the matrix elements $\bra{0} \hat{J}^z_i \ket{1} \lesssim J$ (see Appendix \ref{sec:appendix:tfim}).
\begin{align*}
\Tilde{\mathcal{J}}_{ij} &= \mathcal{J}_{ij} \frac{ \bra{0} \hat{J}^z_i\ket{1} \boldsymbol{e}_i^z \cdot \bra{0}\hat{J}_j^z \ket{1} \boldsymbol{e}_j^z}{(1/2)^2} \\
g^{zz}_i &= g_J \frac{\bra{0} \hat{J}^z_i \ket{1}}{(1/2)}
\end{align*}
Accordingly, the corresponding values are substantially increased. The resulting values are listed in Table \ref{tab:interactions} and Fig. \ref{fig:pseudospin_comparison} displays the simulated low-energy spectrum based on the rescaled values. The comparison with the full $J=6$ Hamiltonian and the experimental data shows that the dispersion and field dependence are equally well-described by the pseudospin-$1/2$ TFIM. The intensities are in good agreement between both models (Fig. \ref{fig:pseudospin_comparison} d, i), as indicated by the constant-wavevector linecuts. 

\begin{table}[t]
\caption{\label{tab:interactions}%
Fitted interaction values for the bonds labeled in Fig. \ref{fig:overview}, distinguishing between intra- and interchain bonds for Tm1 and Tm2 zigzag ladders. The rescaled values $\Tilde{J}_{ij}$ for the effective pseudospin-$1/2$ model are also listed below.}
\begin{ruledtabular}
\begin{tabular}{ccccc}
&&
\textrm{Bond}&
$\mathcal{J}_{ij}$ (\si{\micro\eV}) & $\Tilde{\mathcal{J}}_{ij}$ (\si{\milli\eV})\\
\colrule
\multirow{4}{*}{intrachain} & $\mathcal{J}_{11}$ & Tm1 leg & 3.029(2) & 0.3011(2) \\
 & $\mathcal{J}_{12}$ & Tm1 rung & 6.615(3) & 0.6574(3) \\
 & $\mathcal{J}_{21}$ & Tm2 leg & 3.643(2) & 0.4483(2) \\
 & $\mathcal{J}_{22}$ & Tm2 rung & 5.817(3) & 0.7159(4) \\
 \hline
\multirow{2}{*}{interchain} & $\mathcal{J}_{\mathrm{inter}}$ & Tm1-Tm2 along $a$ & 5.638(3) & 0.3646(2) \\
& $\mathcal{J}_{\mathrm{inter}}'$ & Tm1-Tm2 along $b$ & 1.990(2) & 0.1287(2)
\end{tabular}
\end{ruledtabular}
\end{table}

\section{Discussion}

Our analysis provides insight into the interplay between competing interactions and the energy gap separating the non-Kramers pseudodoublet of SrTm\textsubscript{2}O\textsubscript{4}. Both factors suppress magnetic order, and disentangling their combined influence on the magnetic properties requires a clear microscopic picture of the relevant energy scales. This information is most directly accessible through inelastic neutron scattering experiments. 

In SrTm\textsubscript{2}O\textsubscript{4}, it is noteworthy that the non-Kramers nature of Tm\textsuperscript{3+}, a complicated CEF Hamiltonian and strong magnetic anisotropy altogether result in a remarkably simple effective spin Hamiltonian in terms of the TFIM, a canonical example of quantum magnetism. The transverse field is intrinsically determined by the CEF gap $\Delta_{\mathrm{Tm2}} = \SI{1.24}{\milli\eV}$ and $\Delta_{\mathrm{Tm1}} = \SI{3.33}{\milli\eV}$ and cannot be tuned by an external magnetic field. Compared to the interactions along the rungs of the zigzag ladder $\Tilde{\mathcal{J}}_{\mathrm{rung}}$ ($\Tilde{\mathcal{J}}_{12}$ for Tm1 and $\Tilde{\mathcal{J}}_{22}$ for Tm2), the CEF splitting is the dominant energy scale with $\Delta / \Tilde{\mathcal{J}}_{\mathrm{rung}} \approx 1.7$ for the lower band (Tm2). In the pseudospin language, the transverse field destroys magnetic order by introducing quantum fluctuations, pushing the system towards a quantum paramagnetic phase. The pseudospins are polarized along the transverse-field direction. Crucially, after transforming back to the  \enquote{real} total angular momentum description, there is no magnetic moment in this phase, as $\langle \hat{S}^x_i \rangle $ only describes the occupation difference between the CEF ground and first excited singlet state. Therefore, the quantum paramagnetic phase of non-Kramers pseudodoublet systems does not fit into the semiclassical notion of a paramagnet with randomly fluctuating magnetic moments, which are fixed in their absolute value but oriented in an arbitrary direction. There are no static magnetic moments, and each atom occupies the single-ion singlet ground state. 

\begin{figure}[t]
\includegraphics[width=\linewidth]{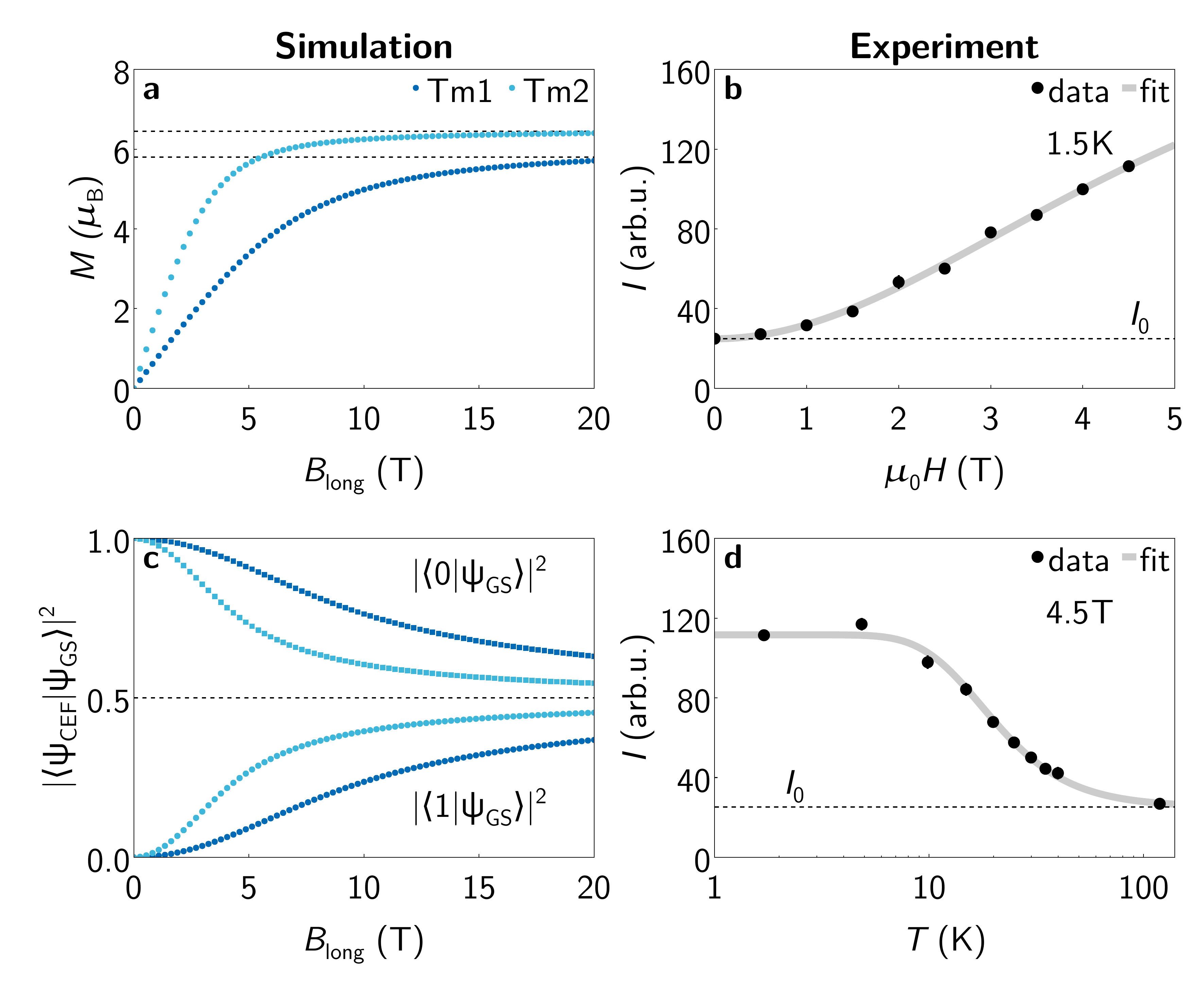}
\caption{\label{fig:calc-field_diffraction}Calculated (a, c) and measured (b, d) field-induced properties of the magnetic ground state. The magnetic field, plotted as a function of the local longitudinal component $B_{\mathrm{long}}$ along $z$, induces mixing between the lowest CEF states (c). Starting from a full CEF ground state population for both Tm sites at zero field, the mixing rises continuously below $\mu_0 H = \SI{20}{\T}$. As a consequence, the local spin polarization increases accordingly, with the spins pointing along the local Ising axes. This gives rise to a field-induced magnetic structure with $\boldsymbol{k} = (0,0,0)$, leading to magnetic intensity at certain Bragg peaks, as illustrated in panel (b) for the field dependence of reflection $(140)$/$(121)$/$(201)$ and in panel (d) for its temperature dependence at $\SI{4.5}{\T}$.}
\end{figure}

However, applying a magnetic field mixes the singlet CEF levels, giving rise to a magnetic moment that grows with increasing external field. Fig. \ref{fig:calc-field_diffraction}a shows the calculated field-induced magnetic dipole moment for each Tm site as a function of the local longitudinal magnetic field. Initially, it rises linearly with the external field and eventually saturates above \SI{20}{\T}. This behavior originates from the field dependence of the ground state, expressed in the basis of the CEF eigenstates  $\ket{0}$ and $\ket{1}$ for both Tm sites, as indicated in Fig. \ref{fig:calc-field_diffraction}c. The coefficients $\lvert \braket{0 |\Psi_{\mathrm{GS}}}\rvert^2$ start at $1$ and $\lvert \braket{1 |\Psi_{\mathrm{GS}}}\rvert^2$  at $0$, indicating no mixing at zero field; the former decreases while the latter increases, both approaching $0.5$ as the induced magnetic moment grows. These calculations were carried out using SU(N)NY and were validated by neutron powder diffraction data as a function of the applied magnetic field; results and model are discussed in detail in Appendix D. Magnetic intensity emerges at commensurate lattice positions, in agreement with the growth of the available total magnetic moment, as shown in Fig. \ref{fig:calc-field_diffraction}b. The temperature dependence of the integrated intensity of a Bragg peak with field-induced intensity is plotted in Fig. \ref{fig:calc-field_diffraction}d. The induced moment levels off below the temperature equivalent to the CEF gap and decreases above it, due to the thermal population of the CEF levels. Both the field and temperature dependence of the diffraction data are described by the same expression.

Furthermore, if interactions are sufficiently strong, they can overcome the transverse field and spontaneously induce an ordered magnetic moment $\langle \hat{S}_i^z \rangle $. On a mean-field level, the possibility of an interaction-induced moment depends on the ratio of the interaction strength to the CEF splitting, defining the dimensionless control parameter $A$ \cite{Thalmeier2024, Thalmeier2025}. Above a quantum critical point at $A=1$, spontaneous magnetic moments are predicted, while for $A<1$, the system remains non-magnetic. For SrTm\textsubscript{2}O\textsubscript{4}, this value amounts to $A\approx 0.49$, indicating that the single-ion physics dominates in spite of the strongly dispersing CEF excitations, which imply sizable interactions (see Appendix \ref{appendix:critical_ratio}).

\begin{figure}
    \centering
    \includegraphics[width=0.75\linewidth]{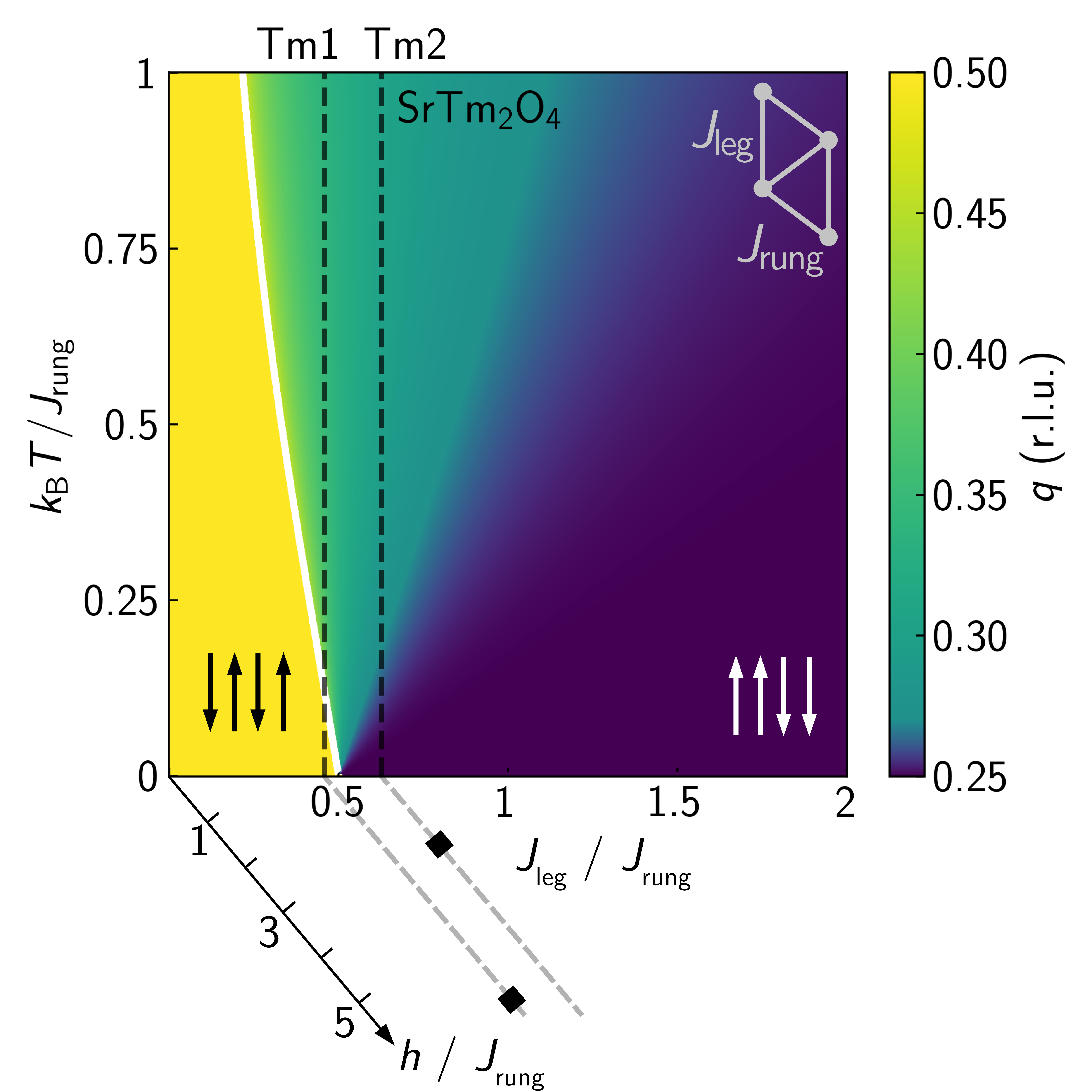}
    \caption{Phase diagram of the $J_1$-$J_2$ Ising chain as a function of the interaction ratio and temperature. The wavevector $q$ of spin-spin correlations is illustrated without transverse field $h=0$, separating temperature-dependent incommensurate spin-spin correlations from a temperature-independent commensurate regime. Arrows indicate the zero-temperature ground state, which is a simple Néel state for $J_{\mathrm{leg}} / J_{\mathrm{rung}} < 0.5$ and a double Néel state for $J_{\mathrm{leg}} / J_{\mathrm{rung}} > 0.5$. The interaction ratios for Tm1 and Tm2 (dashed lines) are close to the critical value $0.5$. Note the transverse field $h$, which is the dominant energy scale for Tm1 and Tm2, destroys static magnetic order. }
    \label{fig:phase_diagram_zigzag_ladder}
\end{figure}

To better understand the role of the interactions, we can focus on individual one-dimensional triangular zigzag ladders and interactions along the legs and diagonal rungs of the ladder. This bond topology can be mapped to an equivalent one-dimensional chain of Ising spins with nearest ($J_1$) and next-nearest neighbor ($J_2$) interactions given by the rungs and legs, respectively \cite{Fennell2014}. With antiferromagnetic $J_1$ and $J_2$, interactions along the one dimensional spin chain are frustrated, and the ground state depends on the ratio $\alpha = J_2 / J_1$ \cite{Liebmann1986}. If $J_1$ dominates ($\alpha < 0.5$), the ground state is a simple Néel state, whereas for dominant $J_2$ ($\alpha > 0.5$), a double Néel state is lower in energy. At $\alpha = 0.5$, segments of both spin configurations become macroscopically degenerate. In the case of SrTm\textsubscript{2}O\textsubscript{4}, the ratios for the individual chains are $\alpha_{\mathrm{Tm1}} \approx 0.46 $ and $\alpha_{\mathrm{Tm2}} \approx 0.63$. However, this does not take into account the transverse field term, which prevents static order and can also lead to additional intermediate phases with algebraically decaying spin-spin correlations \cite{Beccaria2007, Chandra2007}. Fig. \ref{fig:phase_diagram_zigzag_ladder} shows the interaction ratio of the zigzag chains in SrTm\textsubscript{2}O\textsubscript{4} and the relative strength of the transverse field $h/J_{\mathrm{rung}}$. Comparing the expected wavevector of spin-spin correlations in the $h=0$ case with the observed band minima of the dispersing CEF excitations underlines the effect of competing interactions on the magnetic excitation spectrum on top of the transverse field. 

\section{Conclusion}

We provide a comprehensive explanation of the magnetic excitation spectrum of a non-Kramers system with competing interactions based on an extensive set of temperature- and field-dependent inelastic neutron scattering measurements. To disentangle the influence of competing interactions and the CEF splitting, a precise determination of the relevant energy scales from experimental measurements is crucial. By fitting the spectrum using the full $J=6$ Hamiltonian and generalized spin-wave theory, we obtained the relevant interaction parameters. Due to the non-Kramers nature of the isolated pseudodoublet and strong single-ion anisotropy, the TFIM with the CEF splitting representing the intrinsic transverse field reproduces the data equally well. In SrTm\textsubscript{2}O\textsubscript{4}, the transverse field turns out to be the dominant energy scale, which is also indicated by the control parameter $A<1$. Simultaneously, competing interactions along quasi one-dimensional zigzag chains shape the dispersion of the CEF excitations. This study of SrTm\textsubscript{2}O\textsubscript{4} and the modeling approach we outlined to describe its excitation spectrum can be applied more generally to non-Kramers pseudodoublet systems and offers a route to better understand TFIM systems in low dimensional, two dimensional, and highly geometrically frustrated lattices.

\begin{acknowledgments}
This work is based on
experiments performed at the Swiss spallation neutron source SINQ, Paul Scherrer Institute, Villigen, Switzerland. We thank Jens Jensen for fruitful discussions.
\end{acknowledgments}
Author contributions:
M.S.: experiment, data analysis, writing and conceptualization.
D.M.: experiment, analysis support, review and editing.
J.L.: experiment and analysis support.
A.B.K.: experiment and analysis support.
V.P.: experiment support.
H.-F.L.: conceptualization and review.
D.Q.: experiment, analysis, conceptualization, review, editing and supervision.
\appendix

\section{Experimental Details}

The neutron multiplexing spectrometer CAMEA \cite{Lass2023} at
SINQ-PSI was used to measure the low-energy excitation
spectra in SrTm\textsubscript{2}O\textsubscript{4}. Data reduction and analysis were performed using the software MJOLNIR \cite{Lass2020} and the Julia software package SU(N)NY was used for modeling \cite{sunny}. All experiments were performed on a large cylindrical single crystal of mass $\approx$ \SI{3.2}{\g}. For measurements at dilution temperatures and under magnetic field, the crystal was mounted on a copper holder to access the scattering plane spanned by the $( 2 \; 1 \; 1)$ and $(1 \; 2 \; 0)$ directions. The magnetic field was applied along a low-symmetry direction perpendicular to the scattering plane (\SI{31}{\degree} with respect to the $a$-axis and \SI{24}{\degree} out of the $ab$-plane). Measurements were conducted at magnetic fields between $\mu_0 H = \SI{0}{\T}$ and \SI{4.5}{\T} and at temperatures of $T=\SI{0.1}{\K}$ (\SI{0}{\T} and \SI{2}{\T}) and $T=\SI{1.8}{\K}$ (\SI{3}{\T}, \SI{3.5}{\T} and \SI{4.5}{\T}). Measurements in the $(h \; 0 \; l)$ and $(0 \; k \; l)$ plane were performed at $T=\SI{1.6}{\K}$ and have been reported in Ref. \cite{Castro2025}.

The field-induced spin structure was studied using the neutron diffractometer DMC at SINQ-PSI with a wavelength of $\lambda = \SI{2.45}{\AA}$, $m = \SI{5}{\g}$ of powder was pressed into pellets to fix the powder orientation while applying a magnetic field. The powder was measured under a ZFC protocol, at $T = \SI{1.5}{\K}$, \SI{30}{\K}, and \SI{120}{\K} with $\mu_0 H = \SI{0}{\T}$ and \SI{4.5}{\T}. Subsequently, diffraction patterns were acquired in an applied magnetic field at $T = \SI{1.5}{\K}$ for fields in the range $\mu_0 H = \SI{0}{\T}$ to \SI{4.5}{\T}. Diffraction patterns were also acquired at $\mu_0 H = \SI{4.5}{\T}$ between $T = \SI{1.5}{\K}$ and \SI{40}{\K}.

All measurements used the same samples, powder and single crystal, characterized in  Refs. \cite{Li2015, BhatKademane2022}.

\section{Effective Transverse-Field Ising Model}
\label{sec:appendix:tfim}
The effective low-energy model was obtained by projecting the full $J=6$ Hamiltonian to the lowest pseudo\-doublet. 

With the low-energy CEF states $\ket{0}  \sim\dfrac{1}{\sqrt{2}} \left( \ket{+} + \ket{-} \right)$ and $\ket{1}  \sim\dfrac{1}{\sqrt{2}} \left( \ket{+} - \ket{-} \right)$, the projector
\[
\hat{\mathcal{P}} = \prod_i \hat{\mathcal{P}}_i \quad \hat{\mathcal{P}}_i = \ket{+}\bra{+} + \ket{-}\bra{-}
\]
and the pseudospin operators
\begin{align*}
\hat{S}^x_i &= \frac{\ket{+}\bra{-} + \ket{-} \bra{+}}{2} \\
\hat{S}^y_i &= \frac{\ket{+}\bra{-} - \ket{-}\bra{+}}{2i}  \\
\hat{S}^z_i &= \frac{\ket{+}\bra{+} - \ket{-}\bra{-}}{2}
\end{align*}
the pseudospin description reads:
\begin{align*}
\hat{\mathcal{P}}_i \hat{J}^\alpha _i \hat{\mathcal{P}}_i &= \bra{0} J^\alpha_i \ket{1} \boldsymbol{e}_i^\alpha  \left( \ket{+} \bra{+} - \ket{-}\bra{-} \right) = \\
&=  \frac{\bra{0} J^\alpha_i \ket{1} \boldsymbol{e}_i^\alpha}{(1/2)} \cdot \hat{S}^z_i  \\
&\approx \frac{\bra{0} J^z_i \ket{1} \boldsymbol{e}_i^z}{(1/2)} \cdot \hat{S}^z_i
\end{align*}
The last step assumes that only the dominant off-diagonal matrix element along the local easy magnetization axis $z$ contributes substantially. The prefactor defines the renormalization of the spin-spin interactions and the effective $g$-factor.
\begin{align*}
\mathcal{J}_{ij}^{\alpha\beta} \hat{J}_i^\alpha \hat{J}_j^\beta &= \mathcal{J}_{ij} \frac{\bra{0} \hat{J}_i^z \ket{1} \boldsymbol{e}_i^z \cdot \bra{0} \hat{J}_j^z \ket{1} \boldsymbol{e}_j^z}{(1/2)^2} \hat{S}^z_i \hat{S}_j^z \\
\mu_{\mathrm{B}}  g_J \hat{\bm{J}} \cdot \bm{B} &= \mu_{\mathrm{B}} g_J \frac{\bra{0} \hat{J}_i^z \ket{1}}{(1/2)} \hat{S}^z_i (\boldsymbol{e}_i^z \cdot \bm{B})  
\end{align*}
For the transverse field, the CEF splitting 
\[
\frac{\Delta_i}{2} \left( \ket{1}\bra{1} - \ket{0}\bra{0} \right)
\]
can be expressed in the $\lbrace \ket{+}, \ket{-} \rbrace$ basis as
\[
-\frac{\Delta_i}{2} \left(\ket{+}\bra{-} + \ket{-}\bra{+}\right) = - \Delta_i \hat{S}^x_i
\]
Time-reversal symmetry dictates that only the $z$-component of the pseudospin carries a magnetic dipole moment, as $\hat{\mathcal{T}} \hat{S}^{x,y}_i \hat{\mathcal{T}}^{-1} = \hat{S}^{x,y}_i$ and $\hat{\mathcal{T}} \hat{S}^{z}_i \hat{\mathcal{T}}^{-1} = -\hat{S}^{z}_i$. Accordingly, only the $z$-component of the pseudospin enters into the neutron scattering cross section. This must be considered in the calculation of the dynamical structure factor for the pseudospin-$1/2$ model and is included in the simulation in Fig. \ref{fig:pseudospin_comparison}. A rescaling factor based on the different spin values $S(S+1) / J(J+1)$ is also necessary.

\section{Calculation of the Critical Ratio}
\label{appendix:critical_ratio}
The existence of a finite interaction-induced expectation value of a local magnetic moment of the pseudo-doublet system requires sufficiently strong interactions compared to the CEF gap. This is captured by the critical ratio and can be derived from the mean-field self-consistency equation for $\langle \hat{J}^z_i \rangle$. On a mean-field level, interactions are captured by the effective molecular field $h^z_i = \sum_j\mathcal{J}_{ij} (\Tilde{\bm{q}}) \langle \hat{J}^z_j \rangle$ and the Hamiltonian can be expressed in the pseudospin basis ($\gamma_i = h^z_i \eta_i$, $\eta_i = \bra{0} \hat{J}_i^z \ket{1}$)
\[
\mathcal{H}_i^{\mathrm{MF}} = \begin{pmatrix}
h_i^z \eta_i & - \Delta_i /2 \\
- \Delta_i /2 & -h_i^z \eta_i
\end{pmatrix} = \gamma_i \hat{\sigma}_i^z - \frac{\Delta_i}{2} \hat{\sigma}_i^x
\]
A finite zero-temperature expectation value $\bra{\Tilde{0}} \hat{J}^z_i \ket{\Tilde{0}}$ in the ground state of the mean-field Hamiltonian $\ket{\Tilde{0}}$  requires that the matrix
\[
A_{ij} = \frac{2\eta_i^2 \mathcal{J}_{ij} (\Tilde{\bm{q}})}{\Delta_i}
\]
has an eigenvalue larger than one. This defines the critical value above which induced moments are predicted to exist from a mean-field perspective.

\section{Field-Induced Magnetic Moments}

\begin{figure}[h]
\centering
        \includegraphics[width=1\linewidth]{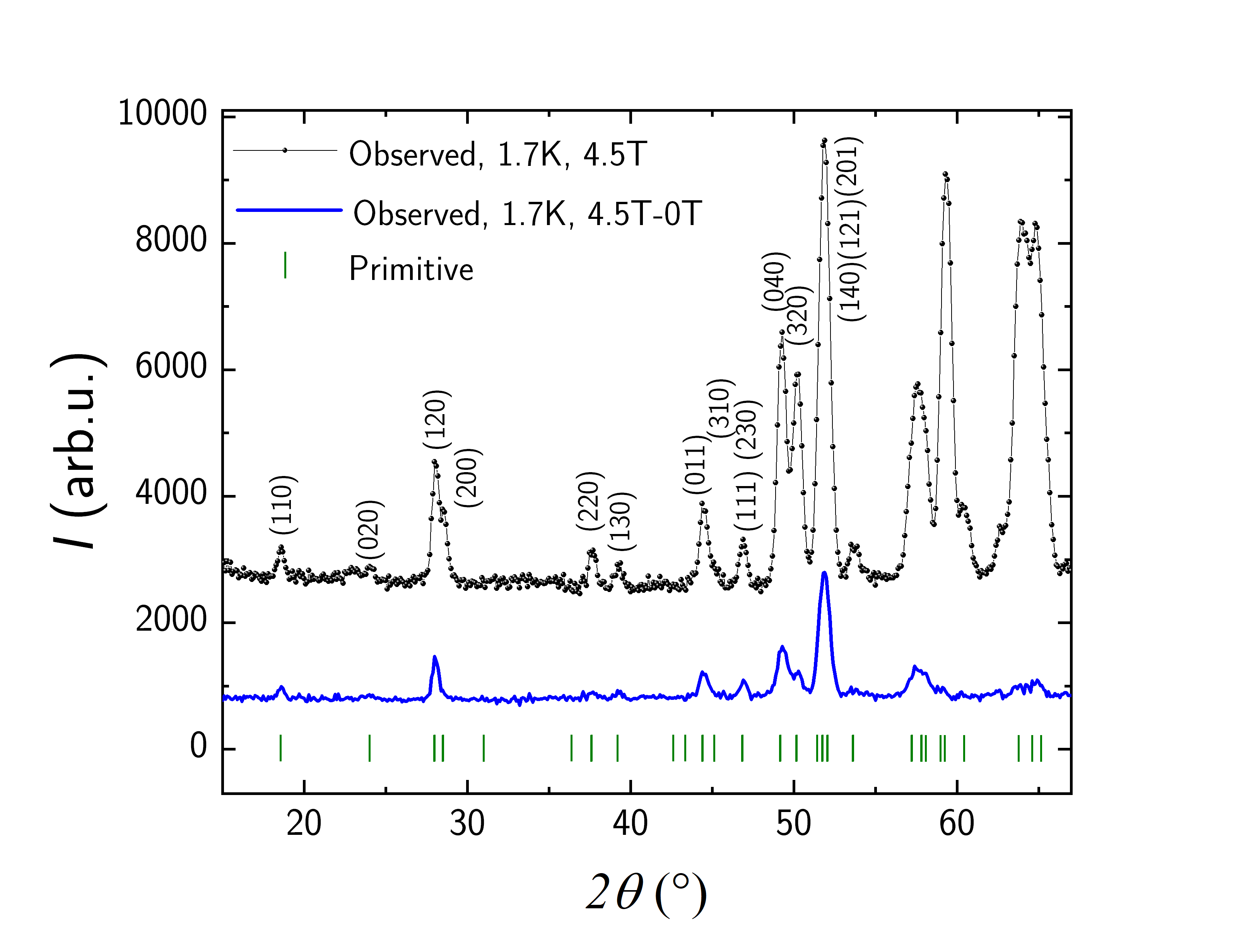}
         \caption{Neutron powder diffraction pattern observed at \SI{1.7}{\K} and \SI{4.5}{\T} (black circles) along with the difference between the \SI{4.5}{\T} and \SI{0}{\T} datasets (blue line) at the same temperature, which is attributed as the magnetic component. Vertical bars are the expected Bragg peak positions for the space group \emph{62. Pnam} and a propagation vector $\bm{k} = (0,0,0)$.}
    \label{fig:DMC2}
\end{figure}

A finite magnetic moment is induced in an external magnetic field, due to the field-induced mixing of the singlet CEF states separated by the small CEF gap $\Delta$. To verify this, neutron powder diffraction as a function of temperature and field was performed. Figure \ref{fig:DMC2} shows the diffraction pattern measured at $ T = \SI{1.5}{\K}$ and $\mu_0 H = \SI{4.5}{\T}$, as well as a component thought to be purely magnetic, extracted from the difference between the \SI{4.5}{\T} and \SI{0}{\T} datasets at the same temperature. Reflections $(120)$, $(040)$ and $(140)/(121)/(201)$ are substantially enhanced.  No additional reflection was found that did not follow the extinction rules for \emph{62. Pnam}, indicating a propagation vector $\bm{k} = (0,0,0)$ of the ordered magnetic structure. 

It is crucial to note that in an applied magnetic field, the powder sample has a preferred orientation along $\langle 100 \rangle$, consistent with the easy axis of the magnetization, as previously reported in Ref. \cite{BhatKademane2022}. Thus, a realistic refinement of the magnetic component is not possible due to the random orientation of the polycrystalline sample with respect to the magnetic field. However, an analysis of magnetic intensities and calculated structure factors for various models is presented in Table \ref{tab:DMC_intensities}. These have been generated using 
\texttt{FullProf} \cite{Carvajal1993}. Possible magnetic structures (irreducible representations IRs) consistent with \emph{62. Pnam} and propagation vector $\bm{k} = (0,0,0)$ were found using \texttt{BasIREPS} \cite{Carvajal1993}. The 8 IRs identified are $\Gamma_1$($C_x F_y$), $\Gamma_2$($F_x C_y$), $\Gamma_3$($G_x A_y$), $\Gamma_4$($A_x G_y$), $\Gamma_5$($C_z$), $\Gamma_6$($F_z$), $\Gamma_7$($G_z$), and $\Gamma_8$($A_z$), where the spin/magnetic moment orientation for each site (4 for each Tm) could be described with the basis vectors $F(\uparrow \uparrow \uparrow \uparrow )$, $C(\uparrow \uparrow \downarrow \downarrow)$, $G(\uparrow \downarrow \downarrow \uparrow)$ and $A(\uparrow \downarrow \uparrow \downarrow )$. From this list of IRs, components of the magnetic moment along the $c$-axis were excluded, as the calculated structure factors differ significantly from those found experimentally. This is also in agreement with magnetization results that show that the $c$-axis is the hard axis. The most feasible magnetic structure within this set is $\Gamma_2$($F_xC_y$).  This magnetic representation corresponds to Shubnikov space group (OG setting) \emph{62.447 Pna'm'} (representation mGM3+)  \cite{Petricek2014}.
In addition to these IRs, two magnetic structures that preserve the Ising anisotropy axes were considered (Ising 1 and Ising 2 in Table \ref{tab:DMC_intensities}), however, the calculated structure factors do not match the experimental integrated intensities. When refinements were attempted, the structure tended to converge to structures with the basis vector $F_x$ for both sites, whereas the component along $y$ could not be defined. The table suggests that the peaks $(121)$ and $(040)$ have a significant contribution from the $F$ basis vector preferring $x$ polarization, whereas the peaks $(120)$ and $(111)$ have significant contribution from the $C$ basis vector. In the case of $(111)$ the $C$ basis vector prefers $y$ polarization along with $(121)$.

\begin{table*}[htbp]
\centering
\label{tab:DMC_intensities}
\caption{List of integrated intensities of representative magnetic Bragg peaks fitted from the $4.5$~T minus $0$~T datasets, normalized to the strongest peak (percentages). This list is compared to the absolute squares of the calculated structure factors for 
four of the expected irreducible representations for the given space group, as well as two magnetic structures that follow the direction of the Ising axis and an additional magnetic structure a force refinement tends to converge into. }
\begin{tabular}{lcccccccc}
\toprule
& IRs & $\Gamma_1$ & $\Gamma_2$ & $\Gamma_3$ & $\Gamma_4$ & Ising 1  & Ising 2 & Convergence \\
\hline
$(hkl)$ & Int. intensity & $C_xF_y$  & $F_xC_y$ & $G_xA_y$ & $A_xG_y$ & $F_xG_y$ & \shortstack{Tm1: $G_xF_y$\\ Tm2: $F_xG_y$} & \shortstack{Tm1: $F_xG_y$\\ Tm2: $F_xF_y$}\\
\hline
(100) & 0 & -- & 0 & 0.7 & 3 & 4.4 & 0.9 & 3 \\
(110) & 5 & 0.8 & 1.8 & 0.6 & 3 & 4 & 16 & 1.3 \\
(020) & 0 & -- & 1.1 & -- & 64.5 & 0.8 & 0.9 & 1 \\
(120)/(200) & 19 & 93 & 1.2 & 2.3 & 1.3 & 6.6 & 6.2 & 12 \\
(011) & 14 & 0.1 & 3.4 & 0.2 & 1.5 & 4 & 32 & 6.2 \\
(111)/(230) & 7 & 16 & 4.8 & 10.5 & 3.7 & 4 & 36 & 10 \\
(040) & 37 & -- & 24 & -- & 6 & 20 & 29 & 25 \\
(320) & 15 & 4.8 & 12 & 0.1 & 0.7 & 10 & 21 & 13 \\
(140)/(121)/(201) & 100 & 94 & 100 & 70 & 20.5 & 100 & 100 & 100 \\
\hline
\end{tabular}
\end{table*}

The field and temperature dependence of the induced moment can be expressed as 
\[
M = \frac{2\mu_{01} ^2 B}{\epsilon} \tanh\left( \frac{\beta \epsilon}{2} \right) 
\]
with $\epsilon = \sqrt{\Delta^2 + (2\mu_{01}B)^2}$, $\mu_{01} = \mu_{\mathrm{B}} g_{\mathrm{J}} \bra{0}\hat{J}^z\ket{1}$ and $\beta = 1 /(k_{\mathrm{B}}T)$. For small fields, $B \ll \Delta / (2 \mu_{01} )$, the induced moment $M$ is approximately linear in $B$ and saturates at high fields $B\gg \Delta / (2\mu_{01} )$. This is reflected in the simulation in Fig. \ref{fig:calc-field_diffraction}, which agrees well with the diffraction data for both the field and temperature dependence. 

\section{Comparison to RPA}
\begin{figure}[ht]
\centering
  \includegraphics[width=\linewidth]{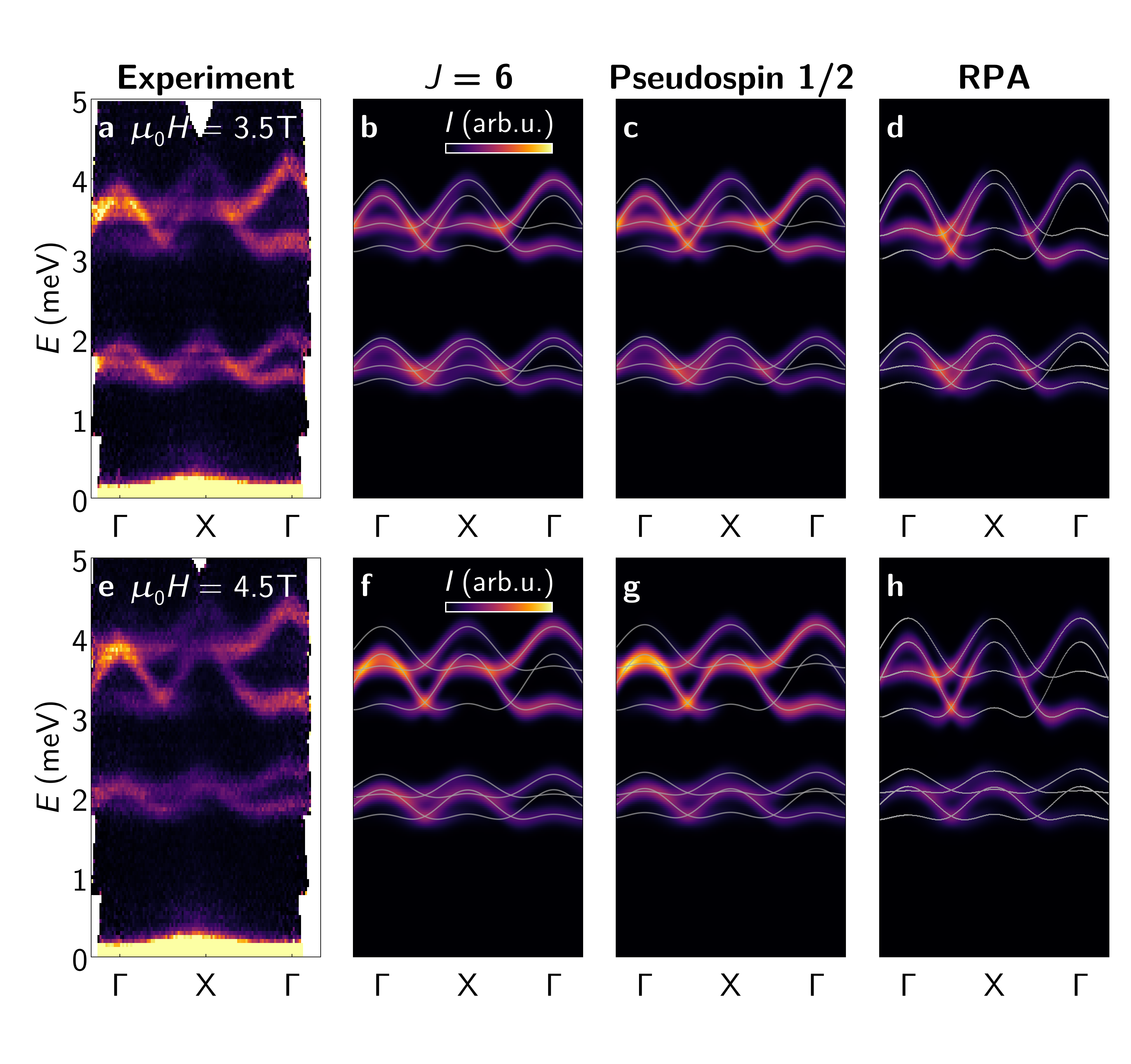}
        \caption{Comparison between experiment and modeling at finite magnetic field for spin wave theory and RPA. All methods are in good agreement with the experimental data.}
    \label{fig:allvsexp1}
\end{figure}

Equivalently, the low-energy excitation spectrum can be calculated by treating the effects of intersite exchange couplings $\mathcal{J}_{ij}$ within the random phase approximation (RPA)
\[
\chi(\boldsymbol{q}, \omega) = (1-\chi_0(\omega) \mathcal{J}(\boldsymbol{q}) )^{-1} \chi_0(\omega)
\]
starting from the single-ion susceptibility $\chi_0(\omega)$ of the CEF level scheme. As depicted in Fig. \ref{fig:allvsexp1}, the RPA approach can be compared to generalized spin-wave theory as implemented in SU(N)NY, which describes the low-energy spectrum in terms of Schwinger bosons representing the excitations from the mean-field ground state to higher excited states. At zero temperature, both theories are expected to yield the same predictions at linear order up to numerical errors. While finite temperatures are straightforwardly incorporated into the RPA approach through the thermal populations of the CEF levels, generalized spin-wave theory requires a statistical method (Langevin dynamics) to model the temperature dependence. Note that the pseudospin-$1/2$ model, on the other hand, truncates the CEF level scheme after the first excited state and is therefore not guaranteed to be equivalent to RPA or the full $J=6$ generalized spin-wave theory model unless the occupation of higher CEF levels can be neglected. 

\end{document}